\documentclass[letterpaper,10pt,conference]{ieeeconf}

\IEEEoverridecommandlockouts

\usepackage{cite}
\usepackage{graphics}
\usepackage{graphicx}

\usepackage{epsfig}
\usepackage{amsmath}
\usepackage{amssymb}
\usepackage[caption=false,font=footnotesize]{subfig}
\usepackage{booktabs}
\usepackage{threeparttable}
\usepackage{dblfloatfix}
\usepackage{tikz}

\usepackage{colortbl}
\definecolor{seedsdgray}{gray}{0.45}

\newcommand{\seedsd}[1]{\textsubscript{\textcolor{seedsdgray}{#1}}}
\definecolor{trained}{gray}{0.88}
\usetikzlibrary{positioning,arrows.meta,calc,fit,backgrounds}

\title{\bf Physics-Informed Randomly Masked Observers for CBF-Based UAV Control Under Continuous Measurement Loss and Model Mismatch}

\author{Guanlin Wu, Sounghwan Hwang, Yifan Guo, Kartik A. Pant, Minhyun Cho, and Inseok Hwang\thanks{This work has been submitted to the IEEE for possible publication. Copyright may be transferred without notice, after which this version may no longer be accessible.}\thanks{G. Wu, S. Hwang, Y. Guo, K. A. Pant, M. Cho and I. Hwang are with the School of Aeronautics and Astronautics, Purdue University, West Lafayette, IN 47907, USA (e-mail: \{wu2408, hwang214, guo781, kpant, cho515, ihwang\}@purdue.edu).}}

\begin{document}

\maketitle

\begin{abstract}
Control barrier function (CBF) safety filters provide a computationally efficient approach to enforcing safety in unmanned aerial vehicles (UAVs). However, model mismatch arising from actuation delays and external disturbances can cause estimation errors to accumulate during continuous measurement loss (i.e., blackouts), reducing the effectiveness of CBF-based safety filters. In practice, the next measurement may arrive too late to prevent a collision. We propose PiRaMO, a physics-informed observer that compensates for unknown model mismatch even in the absence of new measurements. Our approach effectively combines a physics prior derived from the nominal dynamics with a recurrent network that estimates the state residual from earlier measurements and control inputs. We train PiRaMO with random blackout masking to maintain accurate state estimates throughout blackouts of varying onset and duration. Simulations show that PiRaMO achieves the highest overall safe completion rate and generalizes to delays and crosswinds beyond the training range. Trained solely in simulation, PiRaMO safely completes 14 of 15 real-world flights under wind disturbances.
\end{abstract}


\section{Introduction}
\label{sec:intro}
\suppressfloats[t]
\begin{figure}[t]
    \centering
    \includegraphics[width=\columnwidth]{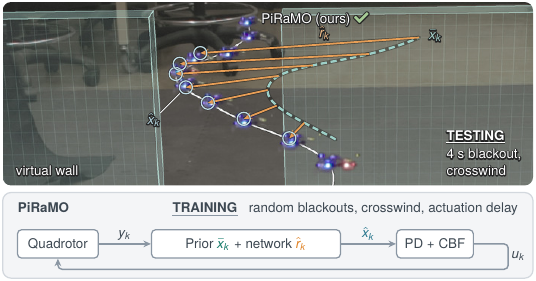}
    \caption{PiRaMO in a real flight with a 4~s blackout under wind disturbances.
    The physics prior $\bar x_k$ drifts, and the network residual $\hat r_k$ corrects the prior to the estimate $\hat x_k$.}
    \label{fig:teaser}
\end{figure}

Unmanned aerial vehicles (UAVs) increasingly operate in
unstructured environments.
Given the potentially severe consequences of collisions,
ensuring safety during flight is critical to UAV operation.
For example, in 2012, a UAV crashed into its ground control
vehicle several minutes after losing GPS signals, resulting
in the loss of one life~\cite{rcc2016uav}.
Control barrier functions (CBFs) provide formal safety
guarantees by imposing state-dependent constraints on
control inputs~\cite{ames2019control,xiao2019control}.
In practice, these safety guarantees rely on accurate state estimates.
Our goal in this work is to maintain accurate state estimates for CBF-based UAV control under measurement loss and unknown model mismatch.

\begin{figure*}[t]
    \centering
    \vspace*{2.5pt}%
    \includegraphics[width=\textwidth]{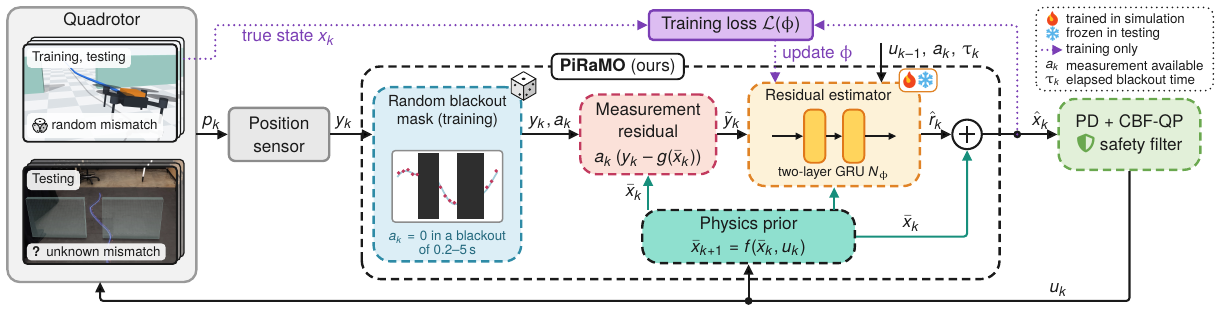}\par\vspace{-2.5pt}
    \caption{Overview of the proposed PiRaMO framework. The residual estimator $N_\phi$ estimates the state residual $\hat r_k$ relative to the physics prior $\bar x_k$ from the measurement residual $\tilde y_k$, with nominal dynamics $f$ and measurement function $g$. During training, random blackout masks simulate measurement loss.}
    \label{fig:method}
\end{figure*}

In remotely controlled UAVs, a telemetry interruption leaves the ground station without onboard measurements, including inertial measurements~\cite{edwards2021bowtie,williams2008documentation}.
During a \textit{blackout}, defined as a continuous period without measurements, model-based observers rely on the nominal system dynamics to propagate state estimates. Model mismatch arising from unmodeled actuation delays and wind disturbances can introduce substantial estimation errors. Without measurement updates, these errors may accumulate, causing the safety filter to underestimate collision risk. Therefore, reliable state estimation under blackouts and unknown model mismatch is essential for safe UAV operation.

The extended Kalman filter (EKF), augmented EKF (Aug. EKF)~\cite{sinopoli2004kalman,hentzen2019disturbance}, and KalmanNet~\cite{revach2022kalmannet} rely on measurement innovations to correct state predictions. During blackouts, these innovations are unavailable, limiting their ability to compensate for unknown model mismatch.
Rather than correcting state estimates, measurement-robust and belief CBFs~\cite{cosner2021measurement,vahs2023belief} account for state uncertainty through safety margins, potentially leading to conservative control.
A further challenge is that the onset and duration of blackouts are often unpredictable. Existing approaches to control under measurement loss derive upper bounds on the interval between measurements
~\cite{sweatland2026adaptive}
or assume such a bound
~\cite{breeden2024robust}.
However, since blackout onsets and durations depend on the operating environment, it may be difficult to ensure that a given bound is satisfied in practice.

Random masking~\cite{he_masked_2022} offers a promising approach to handling unpredictable measurement loss.
By randomly removing portions of the input during training, masked training encourages models to extract relevant information from the remaining inputs and has improved robustness to sensor failures~\cite{skand2024simple,brandt2025faults}.
While random masking exposes models to diverse measurement loss patterns, it does not explicitly account for estimation errors induced by unknown model mismatch. The nominal system dynamics provide a natural reference for learning such errors by predicting how the state evolves in response to control inputs.

We therefore propose PiRaMO, a \textbf{P}hysics-\textbf{I}nformed, \textbf{Ra}ndomly \textbf{M}asked \textbf{O}bserver that combines a physics prior with recurrent residual learning and is trained with randomly generated blackouts (Fig.~\ref{fig:teaser}).
To address unknown model mismatch, a physics prior propagates a nominal trajectory using the known dynamics and control inputs.
A recurrent network then estimates the state residual, allowing PiRaMO to capture the effects of unknown model mismatch without explicitly specifying its form.
Separating the nominal system dynamics from the learned residual is intended to improve generalization beyond the training range.
To address unpredictable blackouts, random blackout masking removes all measurements over contiguous time intervals of varying onset and duration during training, exposing the observer to diverse blackout patterns without assuming a specific sensor fault model.
Therefore, our proposed method provides a simple yet effective approach to state estimation under measurement blackouts and unknown model mismatch.
Monte Carlo simulations of gate crossing show that, with a 4~s blackout, PiRaMO safely completes over 99\% of the episodes under both delay and crosswind, substantially outperforming the baselines under crosswind.
PiRaMO also generalizes to measurement loss ratios, delays, and crosswinds beyond the training range.
Finally, Crazyflie experiments demonstrate that PiRaMO, trained exclusively in simulation, transfers to real-world flights and achieves the lowest position error under delay, a crosswind injected in software, and the airflow of a real fan.

Our main contributions are summarized as follows.
\begin{itemize}
    \item We propose PiRaMO, a randomly masked observer framework for CBF-based control that maintains reliable state estimates during blackouts without assuming a predefined measurement loss pattern.
    \item We integrate a physics prior with recurrent residual learning to compensate for unknown model mismatch without prescribing its form.
    \item Simulations and real-world experiments show that PiRaMO achieves the best overall safe completion rate under diverse blackouts and better generalization to delays and crosswinds beyond the training range.
\end{itemize}
\section{Related Work}
\label{sec:related}

\textbf{Safety filters under state uncertainty.}
Safety filters aim to enforce safety constraints during system operation, which requires proper handling of uncertainty in state estimates.
Measurement-robust and observer-based CBFs incorporate bounds on perception or estimation errors~\cite{cosner2021measurement,agrawal2022safe}, while belief CBFs incorporate estimator covariance for risk-aware control~\cite{vahs2023belief}.
However, their effectiveness relies on a reliable characterization of the estimation uncertainty.

\textbf{State estimation under measurement loss.}
Prior work analyzed Kalman filtering under random measurement loss when the system model is known~\cite{sinopoli2004kalman,huang2007stability}.
An augmented filter treats the disturbance as an additional state and estimates the disturbance state when measurements arrive~\cite{hentzen2019disturbance}. When measurements are missing, prediction depends on the nominal system dynamics.
KalmanNet~\cite{revach2022kalmannet} learns the measurement-update gain for partially known dynamics but still predicts the state with the given model, and model errors therefore accumulate during a blackout.
The proposed method instead estimates the state residual at every time step, even when measurements are missing.

\textbf{Physics-informed residual learning.}
Physics-informed learning combines known system dynamics with data-driven models of unknown dynamics to improve prediction accuracy.
To improve trajectory estimates under model mismatch, Satorras et al.~\cite{satorras2019combining} add a learned correction to a model-based Kalman smoother. For online quadrotor odometry, Cioffi et al.~\cite{cioffi2023learned} use thrust and gyroscope data to predict displacement as a measurement for an inertial filter. Chee et al.~\cite{chee2022knode} extend residual learning to model predictive control by adding a learned residual to the nominal quadrotor dynamics. However, these methods do not explicitly address state estimation under simultaneous measurement blackouts and unknown model mismatch.

\textbf{Masked training for sensor failures.} Skand et al.~\cite{skand2024simple} train control policies by randomly dropping sensor modalities while retaining at least one modality. Brandt et al.~\cite{brandt2025faults} pretrain an encoder to reconstruct sensor signals using mean, bias, and noise masking. Both approaches use information from the remaining sensors to improve robustness to sensor failures. In contrast, our framework is trained with all measurements masked over intervals of varying onset and duration and explicitly accounts for safety constraints through CBF-based control.
\section{Problem Formulation}
\label{sec:problem}

We consider a discrete-time system
\begin{equation}
    x_{k+1}=f(x_k,u_{k-d})+w_k,
    \label{eq:true}
\end{equation}
where $x_k\in\mathbb{R}^n$ is the state. The control input $u_k\in\mathcal U$ is updated every sampling time step $\Delta t$, with $\mathcal U=\{u\in\mathbb R^m:\|u\|_\infty\le u_{\max}\}$.
The function $f$ denotes the nominal system dynamics, $d\geq 0$ is an unknown actuation delay in time steps, and $w_k\in\mathbb{R}^n$ is an unknown external disturbance.
The observer and the controller only know the nominal model $f$
\begin{equation}
    x_{k+1}=f(x_k,u_k),
    \label{eq:nominal}
\end{equation}
which corresponds to~\eqref{eq:true} with $d=0$ and $w_k=0$.
Here, we refer to the delay $d$ and the disturbance $w_k$ as the \textit{model mismatch}.

The measurement is given by
\begin{equation}
    y_k=g(x_k)+\varepsilon_k,
    \label{eq:measurement}
\end{equation}
where $y_k\in\mathbb{R}^{n_y}$ is the measurement, $g:\mathbb{R}^{n}\to\mathbb{R}^{n_y}$ is the measurement function, and $\varepsilon_k\in\mathbb{R}^{n_y}$ is the measurement noise.
Let the availability flag $a_k\in\{0,1\}$ indicate whether the measurement $y_k$ is available to the observer.
A blackout is a continuous loss of measurements.
The availability flag satisfies
\begin{equation}
    a_k=\begin{cases}
    0, & k\in\textstyle\bigcup_i[k_i,k_i+B_i),\\
    1, & \text{otherwise},
    \end{cases}
    \label{eq:mask}
\end{equation}
where $k_i\geq 1$ and $B_i$ are the onset and the length of the $i$-th blackout, respectively.
We consider either a \textit{single long blackout} or \textit{multiple short blackouts} during a flight. For multiple blackouts, we vary their onset times, durations, and overall missing ratio.

From available measurements, availability flags, and control input history, the observer $\mathcal E$ estimates the state
\begin{equation}
    \hat x_k = {\mathcal E(y_{0:k},a_{0:k},u_{0:k-1})}.
    \label{eq:observer}
\end{equation}
Let $\mathcal O\subset\mathbb{R}^{n}$ be the set of unsafe states, such as the states inside obstacles.
The safety constraint is $x_k\notin\mathcal{O}, \,\, \forall k \in \mathbb{Z}^+$.
We aim to improve the safety of state-feedback control under diverse measurement loss patterns and unknown model mismatch.
\section{Methodology}
\label{sec:method}
In this section, we present the three major components of PiRaMO, including the physics prior with state residual estimation, random blackout masking with closed-loop training, and the CBF with estimated state feedback.
\subsection{Physics Prior and State Residual Estimation}

As illustrated in Fig.~\ref{fig:method}, PiRaMO propagates a nominal trajectory as its physics prior.
The trajectory starts from the state estimate at an earlier time step $s_k$ and uses the control inputs since then.
The prior $\bar x_k\in\mathbb{R}^n$ is given by
\begin{equation}
    \bar x_{s_k}=\hat x_{s_k},\quad
    \bar x_{l+1}=f(\bar x_l,u_l), \,\, l=s_k,\dots,k-1,
    \label{eq:prior}
\end{equation}
where $\hat x_k\in\mathbb{R}^n$ is the state estimate.

The start step $s_k$ is
\begin{equation}
    s_k=\begin{cases}
    \max\{j\le k-M/\Delta t:a_j=1\}, & a_k=1,\\
    s_{k-1}, & a_k=0,
    \end{cases}
    \label{eq:window}
\end{equation}
where $M$ is the prior window in seconds and $s_k=0$ if no such $j$ exists.
The prior thus spans about the last $M$ seconds while measurements are available and extends during measurement loss, so the prior only retains the model error accumulated within the prior window.
The state residual $r_k = x_k - \bar{x}_k \in \mathbb{R}^n$ is the deviation of the state from the prior at time step $k$.
The residual comprises the model error accumulated since time step $s_k$ and the error of the estimate $\hat{x}_{s_k}$.

Rather than estimating the full state, PiRaMO only corrects the prior, as the prior already accounts for the known dynamics and the estimate reduces to the prior when the correction is zero.
During a blackout, the residual cannot be observed and can only be inferred from earlier measurements and control inputs.
We therefore use a recurrent residual estimator $N_\phi$ with parameters $\phi$, whose hidden state summarizes the past measurement residuals and control inputs.
The input of the residual estimator, $z_k\in\mathbb{R}^{n+n_y+m+2}$, is
\begin{equation}
    z_k=[\bar x_k^\top,\tilde y_k^\top,u_{k-1}^\top,a_k,\tau_k]^\top,
    \label{eq:input}
\end{equation}
where $\tilde{y}_k = a_k(y_k - g(\bar{x}_k))$ is the measurement residual with respect to the prior, and $\tau_k$ is the time elapsed since the last available measurement.
From~\eqref{eq:measurement}, $\tilde{y}_k = a_k\big(g(\bar{x}_k+r_k)-g(\bar{x}_k)+\varepsilon_k\big)$, so an available measurement provides noisy information on $r_k$, whereas a blackout provides none.
During a blackout, the previous control input and the elapsed time allow the residual estimator to account for the motion of the system.
The observer then computes
\begin{equation}
    \hat r_k=N_\phi(z_{0:k}),\qquad
    \hat x_k=\bar x_k+\hat r_k,
    \label{eq:estimate}
\end{equation}
so that the state estimate is the physics prior corrected by the output $\hat{r}_k$ of the residual estimator.

\subsection{Random Blackout Masking and Closed-Loop Training}

During training, random blackout masking varies the onset and duration of consecutive missing measurements (Fig.~\ref{fig:method}).

Each blackout in~\eqref{eq:mask} lasts $B_i$ time steps and is followed by $G_i$ available measurements.
The next blackout therefore starts at $k_{i+1}=k_i+B_i+G_i$.

Blackout lengths $B_i$ are sampled uniformly from $B_{\min}$ to $B_{\max}$.
The numbers $G_i$ of available time steps are sampled from a geometric distribution with mean $\mathbb{E}[B_i](1-\rho)/\rho$, which gives an expected missing ratio of
\begin{equation}
    \rho=\frac{\mathbb{E}[B_i]}{\mathbb{E}[B_i]+\mathbb{E}[G_i]}.
    \label{eq:ratio}
\end{equation}

Simulation provides ground-truth states at every time step, including masked steps.
We train the residual estimator $N_\phi$ by minimizing the following mean squared error
\begin{equation}
    \mathcal{L}(\phi)=\frac{1}{T}\sum_{k=1}^{T}\lVert\hat r_k-r_k\rVert^2,
    \label{eq:loss}
\end{equation}
where $T$ is the episode length and both residuals are normalized by the mean and standard deviation of the training residuals.
We backpropagate through each full episode.

\begin{figure*}[htbp]
    \centering
    \vspace*{4pt}%
    \includegraphics[width=\textwidth]{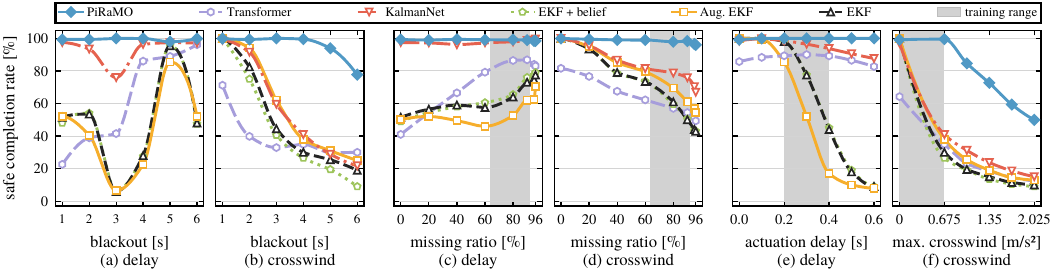}\par\vspace{-4pt}
    \caption{Safe completion rates under delay and crosswind.
(a) and~(b)~one blackout per flight;
(c) and~(d)~multiple blackouts per flight, each lasting up to 5~s;
(e) and~(f)~varying mismatch with a 4~s blackout per flight.
Shading shows the training range, given in (c),~(d) as the 5th--95th percentile of the missing ratio.}
    \label{fig:main}
\end{figure*}

Initial training uses a dataset $\mathcal S_0$ collected with ground-truth state feedback.
In each round, we collect a new dataset in closed loop using the current observer, with newly sampled masks and model mismatches.
Training on the new dataset together with $\mathcal S_0$ exposes the observer to the states that its own estimation errors produce.
We repeat the data collection and training for $R=80$ rounds.
From the last ten rounds, we test the model with the highest safe completion rate (SCR) on validation episodes~\cite{ross2011reduction}.

\subsection{Control Barrier Function}

Let $u_k^{\mathrm{nom}}$ denote the input of a nominal tracking controller evaluated at the state estimate $\hat x_k$. For each obstacle $j$, we use a twice continuously differentiable barrier function $h_j:\mathbb{R}^n\to\mathbb{R}$ such that $h_j(x_k)\geq0$ for all $j$ implies $x_k\notin\mathcal O$.

High-order CBFs extend the guarantees of CBFs~\cite{ames2019control} to constraints with higher relative degree~\cite{xiao2019control}. We assume that each $h_j$ has relative degree two with respect to the nominal continuous-time dynamics associated with~\eqref{eq:nominal}. The CBF safety filter computes the control input by solving
\begin{align} \label{eq:qp}
&u_k=\arg\min_{u\in\mathcal U} \,\, \|u-u_k^{\mathrm{nom}}\|_2^2 \\
&\,\,\mathrm{s.t.} \,\,\, \resizebox{.85\hsize}{!}{$\ddot h_j(\hat x_k,u)+(\alpha_1+\alpha_2)\dot h_j(\hat x_k)+\alpha_1\alpha_2h_j(\hat x_k)\geq0,\quad\forall j$}, \nonumber
\end{align}
where $\alpha_1,\alpha_2>0$ are the CBF gains. When the problem is infeasible, we relax the CBF constraints with penalized slack variables~\cite{zhang2025gcbf}.
\section{Experiments and Validation Using Crazyflie}
\label{sec:experiments}
In this section, we validate the effectiveness of PiRaMO under blackouts and unknown model mismatch via Monte Carlo simulations and Crazyflie real flight tests of a gate-crossing scenario~\cite{falanga2017aggressive, bahnam2026monorace}.
The experiments aim to address the following four questions.\begin{enumerate}
    \renewcommand{\labelenumi}{\textbf{Q\arabic{enumi}.}}
    \item How robust is PiRaMO as blackout duration and total missing ratio vary? (Figs.~\ref{fig:main}(a)--(d))
    \item Does PiRaMO generalize to delay and crosswind beyond the training range? (Figs.~\ref{fig:main}(e) and (f))
    \item How much do the physics prior and random blackout masking contribute? (Table~\ref{tab:ablation})
    \item Does PiRaMO improve safe mission completion on a real quadrotor? (Table~\ref{tab:hardware}, Fig.~\ref{fig:hardware})
\end{enumerate}

\subsection{Experimental Setup}
\label{sec:setup}

Let $x_k=[p_k^\top,v_k^\top]^\top\in\mathbb{R}^4$,
where $p_k$ and $v_k$ denote the position and velocity,
respectively. Two walls are placed at $p_y=20$~m to form a 2.4-m-wide gate, whose center is randomly shifted 2.5~m to the left or right.
Each wall is enclosed by an ellipse with the barrier function $h_j(x_k)=(p_k-c_j)^\top P_j(p_k-c_j)-1$, where $c_j\in\mathbb{R}^2$ is the center and $P_j\in\mathbb{R}^{2\times2}$ is the positive definite shape matrix.
The reference moves forward at 2~m/s and changes lanes between $p_y=10$ and 19~m to align with the opening.
The nominal dynamics $f$ in~\eqref{eq:nominal} is a double integrator~\cite{molnar2021model,zhang2025gcbf} with nonlinear damping, given by
\begin{equation}
\begin{aligned}
    p_{k+1}&=p_k+\Delta t\,v_k,\\
    v_{k+1}&=v_k+\Delta t\big(u_k-c_d q(v_k)\big),
\end{aligned}
\end{equation}
where $q(v)=[v_x|v_x|,v_y|v_y|]^\top$ and $c_d$
is a nonlinear damping coefficient.
The disturbance is a crosswind acting on the lateral velocity, $w_k=\Delta t\,[0,0,\omega(p_{y,k}),0]^\top$, with $\omega(p_y)=A \cdot \exp[-\max(0,18-p_y)/6]$ and $|A|\leq 0.675$~m/s$^2$.
The actuation delay is 0.6, 0.7, or 0.8~s, and each episode includes either delay or crosswind with equal probability.
The measurement function is linear with $g(x_k)=Cx_k$ and $C=[I_2,\,0]$, the measurement noise has standard deviation $\sigma$, and the nominal controller is a PD controller with gains $K_p$ and $K_d$.
All methods use identical model and controller parameters, given by
\begin{equation*}
\resizebox{.85\hsize}{!}{$
\begin{aligned}
    \Delta t &= 0.1\,\mathrm{s}, &
    u_{\max} &= 3.5\,\mathrm{m/s^2}, &
    c_d &= 0.08, &
    \sigma &= 0.05\,\mathrm{m}, \\
    K_p &= 1.35, &
    K_d &= 1.8, &
    \alpha_1 &= 1.5, &
    \alpha_2 &= 1.8,
\end{aligned}
$}
\end{equation*}
where PiRaMO's prior window is set as $M=8$~s.
PiRaMO uses a two-layer GRU as its residual estimator and is trained with blackouts of 0.2--5~s, i.e., $B_{\min}=2$ and $B_{\max}=50$ time steps.
The GRU has 128 hidden units and is trained with AdamW at a learning rate of $3\times10^{-4}$, a weight decay of $10^{-5}$, a batch size of 64, and gradient clipping at 5.
The initial dataset $\mathcal S_0$ and each new dataset contain 256 episodes, and the residual estimator is pretrained for 40 epochs on $\mathcal S_0$ and then trained for 2 epochs in each round.
We use safe completion rate (SCR), i.e., the percentage of episodes reaching the goal without wall contact, as a performance metric.

A single long blackout is defined by position to model occlusion near the gate.
The blackout zone ends 1~m beyond the gate, so every gate crossing occurs without measurements, and we label each blackout zone by the reference's crossing time, from 1 to 6~s.
Repeated short blackouts last 0.2--5~s each, with an expected missing ratio between 0 and 96\%.

The EKF propagates~\eqref{eq:nominal} while measurements are missing.
The Aug. EKF augments the state vector with an acceleration disturbance, modeled as a random walk, to compensate for model mismatch~\cite{hentzen2019disturbance}.
KalmanNet~\cite{revach2022kalmannet} uses nominal prediction with the previous control input during measurement loss, and its gain network, a two-layer GRU, receives the previous control input, the availability flag, and the time since the last measurement in addition to the original features.
KalmanNet thus has the same information as PiRaMO.
The Transformer~\cite{vaswani2017attention} estimates the state directly using two layers with four heads and ALiBi position biases~\cite{press2022train}.
All learned observers share the masks, loss, and closed-loop training of PiRaMO.
All methods use the standard CBF safety filter except EKF + belief~\cite{vahs2023belief}, which tightens each barrier function $h_j$ to $h_j-\kappa\sqrt{\nabla h_j^\top\Sigma\nabla h_j}$,
where $\Sigma$ is the EKF state estimation error
covariance and $\kappa=0.25$.
Each method is evaluated on 200 episodes across five random seeds.

\subsection{Q1: Robustness to Measurement Loss}
\label{sec:main}

Figures~\ref{fig:main}(a)--(d) show that PiRaMO achieves the best overall SCR under both single and repeated blackouts.
With a 4~s blackout, PiRaMO exceeds 99\% under both mismatches, whereas KalmanNet drops from 96.3\% under delay to 40.9\% under crosswind and the EKF baselines stay below 40\%.

A high missing ratio alone does not defeat the EKF baselines (Figs.~\ref{fig:main}(c) and (d)), because some measurements still arrive near the gate and correct the prediction before the error grows.
Under crosswind, a single 4~s blackout at the gate corresponds to a missing ratio of about 25\%.
At comparable missing ratios, the SCRs of the EKF baselines drop from about 90\% under repeated random blackouts to below 40\% under the single blackout.
The EKF baselines rely on measurements between repeated blackouts to correct prediction errors near the gate.
However, the proposed method relies less on such corrections and still maintains an SCR above 99\% under the single 4~s blackout.

The U-shaped SCR in Fig.~\ref{fig:main}(a) depends partly on which part of the lane change the blackout covers.
Under delay, the EKF's lateral error grows in opposite directions in the two halves of the lane change.
A 5~s blackout zone covers both halves, so the two errors largely cancel, whereas a 3~s blackout zone covers only the second half, so the estimation error remains large at the wall. Therefore, the SCR increases from 3 to 5~s.
In additional tests (not shown), the U-shaped SCR exists with measurement noise of 0.15~m and 0.30~m, but disappears in a three gates scenario, so the U-shape is specific to the single-gate route.

\subsection{Q2: Generalization beyond the Training Range}
\label{sec:magnitude}
\label{sec:types}

As shown in Figs.~\ref{fig:main}(e) and (f), PiRaMO maintains high SCR under both actuation delay and crosswind beyond the training range.
We train the learned observers with actuation delays of 0.2--0.4~s and test them with delays of up to 0.6~s (Fig.~\ref{fig:main}(e)).
PiRaMO maintains a near-100\% SCR across the tested delay range, while KalmanNet's SCR falls as delay increases.
In Fig.~\ref{fig:main}(f), with $\lvert A\rvert$ up to 1.5 times the training bound, PiRaMO reaches 85\% SCR and KalmanNet 31\%.

A possible explanation is that the network infers the mismatch from the deviation of the measurements from the physics prior before the blackout and scales its correction accordingly, even beyond the training range.
Under stronger crosswind, the scaled correction may increasingly underestimate the true residual, leading to the gradual decrease in SCR in Fig.~\ref{fig:main}(f).

\begin{table}[h]
\centering
\begin{threeparttable}
\caption{Ablation study with a 4~\textnormal{s} blackout}
\label{tab:ablation}
\footnotesize
\setlength{\tabcolsep}{4pt}
\renewcommand{\arraystretch}{0.95}
\begin{tabular}{lcccc}
\toprule
 & & & \multicolumn{2}{c}{SCR (\%)} \\
\cmidrule(lr){4-5}
Variant & Prior & Masks & Delay & Crosswind \\
\midrule
PiRaMO & $\checkmark$ & $\checkmark$ & 99.8\seedsd{0.3} & 99.5\seedsd{0.5} \\
no prior & -- & $\checkmark$ & 93.2\seedsd{4.8} & 33.2\seedsd{2.4} \\
no masks & $\checkmark$ & -- & 64.2\seedsd{15.1} & 11.8\seedsd{2.5} \\
neither & -- & -- & 2.5\seedsd{4.3} & 0.8\seedsd{1.4} \\
\bottomrule
\end{tabular}
\begin{tablenotes}[flushleft]
\footnotesize
\item[] Mean and standard deviation (gray).
\end{tablenotes}
\end{threeparttable}
\end{table}

\subsection{Q3: Ablation Study}
\label{sec:ablation}

Table~\ref{tab:ablation} shows that high SCR under crosswind requires both random blackout masking and the physics prior.
For ``no prior'', SCR falls slightly under delay but drops from 99.5\% to 33.2\% under crosswind.
The physics prior provides a continuous reference across the blackout and leaves only the residual to the network, and the larger drop under crosswind suggests that residual estimation with the physics prior is particularly beneficial under this mismatch.
For ``no masks'', SCR falls even more than for ``no prior'' under both mismatches.
The ``no masks'' variant is trained with all measurements and relies on frequent updates, whereas PiRaMO is trained with random blackout masks to estimate residuals during blackouts.
In an additional test (not shown) with a shorter prior window of $M=4$~s, SCR falls from 99.8\% to 97.3\% under delay and from 99.5\% to 88.2\% under crosswind, possibly because the deviation from the prior accumulates over a shorter time before the blackout and reveals less of the mismatch.

\begin{figure*}[t]
    \centering
    \vspace*{1pt}%
    \includegraphics[width=\textwidth]{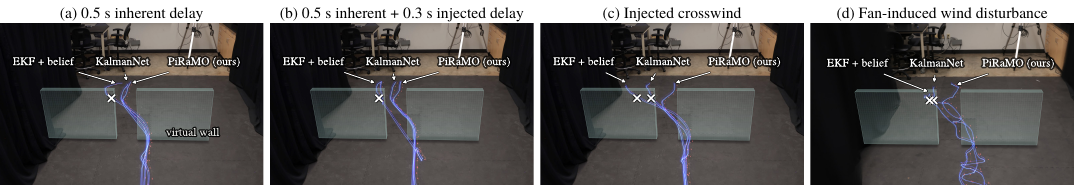}\par\vspace{-1pt}
    \caption{Crazyflie UAV real flight tests~(see supplementary video).
    (a)--(d)~Long-exposure photos.
    Crosses mark wall collisions.}
    \label{fig:hardware}
\end{figure*}

\begin{table}
\centering
\begin{threeparttable}
\caption{Crazyflie UAV flights with a 4~\textnormal{s} blackout}
\label{tab:hardware}
\footnotesize
\setlength{\tabcolsep}{2pt}
\renewcommand{\arraystretch}{0.95}
\begin{tabular}{lcccc@{\hspace{7pt}}cccc}
\toprule
 & \multicolumn{4}{c}{Safe Completions} & \multicolumn{4}{c}{Position RMSE (cm)} \\
\cmidrule(lr){2-5}\cmidrule(lr){6-9}
 & \multicolumn{2}{c}{Delay} & & & \multicolumn{2}{c}{Delay} & & \\
\cmidrule(lr){2-3}\cmidrule(lr){6-7}
Method & 0.5~s & 0.5\,+\,0.3~s & Wind & Fan & 0.5~s & 0.5\,+\,0.3~s & Wind & Fan \\
\midrule
EKF + belief & 2/5 & 2/5 & 3/10 & 3/5 & 15.6 & 24.1 & 16.8 & 22.8 \\
KalmanNet & 5/5 & 5/5 & 3/10 & 4/5 & 4.7 & 7.8 & 11.7 & 11.5 \\
PiRaMO & 5/5 & 5/5 & 9/10 & 5/5 & 2.6 & 6.5 & 3.4 & 8.9 \\
\bottomrule
\end{tabular}
\begin{tablenotes}[flushleft]
\footnotesize
\item[] Position RMSE over the blackout, mean over flights.
\end{tablenotes}
\end{threeparttable}
\end{table}

\subsection{Q4: Crazyflie Quadrotor UAV Experiments}
\label{sec:hardware}

In the flights shown in Fig.~\ref{fig:hardware}, a ground station runs the observer and the safety filter, and sends position references to the onboard controller of the Crazyflie~\cite{zhang2025gcbf}, which tracks the references with motion-capture feedback.
We test four scenarios.
The first two are the inherent delay of about 0.5~s, alone and with a 0.3~s injected delay, both beyond the 0.2--0.4~s training range.
The third is an injected crosswind, with observers trained with crosswind and a 0.4--0.6~s delay.
PiRaMO completes all delay flights and 9 of 10 crosswind flights, compared with 3 of 10 crosswind flights for KalmanNet and EKF + belief (Table~\ref{tab:hardware}).
PiRaMO has the overall smallest estimation error during the blackout.

The fourth is the airflow of a real fan, a 20-inch Utilitech fan (model SFC1-500B) at the first of its three speed settings, with no delay or crosswind injected and the learned observers trained with a simulated fan.
PiRaMO completes all five flights safely, compared with four for KalmanNet and three for EKF + belief, with a position RMSE of 8.9~cm, below the 28.8-cm width of the gate.
The real fan experiment demonstrates that PiRaMO trained in simulation can support CBF-based control under a physical wind disturbance in the real world.
One possible reason is that the physics prior does not depend on how the airflow is modeled in training, and random blackout masking trains the residual estimator to infer the deviation caused by the airflow from the measurements before the blackout.
\section{Conclusion}
\label{sec:conclusion}
In this letter, we propose PiRaMO, a physics-informed observer for CBF-based UAV control under measurement loss and unknown model mismatch.
PiRaMO combines a nominal trajectory with learned residual corrections and uses random blackout masking during closed-loop training.
Simulations demonstrate high safe completion rates under various actuation delay and crosswind conditions, even beyond the training ranges of missing ratios and mismatch magnitudes without retraining.
Real-world flights further show improved safe mission completion under both injected crosswind and physical wind disturbances.
In future work, we will investigate bounds on the estimation error, which allows the CBF safety filter to provide formal safety guarantees.

\let\oldthebibliography\thebibliography
\renewcommand{\thebibliography}[1]{\oldthebibliography{#1}\setlength{\itemsep}{0pt}}

\end{document}